\documentclass[journal]{IEEEtran}
\usepackage[utf8]{inputenc}
\usepackage[T1]{fontenc}
\usepackage{cite}
\usepackage{amsmath,amssymb}
\usepackage{graphicx}
\usepackage{array}
\usepackage{xcolor}
\usepackage{url}
\usepackage{algorithm}
\usepackage{algorithm}
\usepackage{algpseudocode}
\usepackage{enumitem}

\usepackage[colorlinks=true,linkcolor=blue,citecolor=blue,urlcolor=blue]{hyperref}

\usepackage{dblfloatfix}

\setlist[itemize]{left=6pt}
\makeatletter

\renewcommand{\section}{%
  \@startsection{section}{1}{\z@}%
  {1.0ex plus 0.2ex minus 0.2ex}
  {0.4ex plus 0.1ex minus 0.1ex}
  {\normalfont\normalsize\centering\scshape}%
}

\renewcommand{\subsection}{%
  \@startsection{subsection}{2}{\z@}%
  {1.0ex plus 0.2ex minus 0.2ex}
  {0.4ex plus 0.1ex minus 0.1ex}
  {\normalfont\normalsize\itshape}%
}

\renewcommand{\subsubsection}{%
  \@startsection{subsubsection}{3}{\parindent}%
  {0.2ex plus 0.1ex minus 0.1ex}
  {0ex}
  {\normalfont\normalsize\itshape}%
}

\makeatother

\begin{document}

\title{LLM-Assisted Adaptive MILP for Load Restoration\\ with Heterogeneous
Operational Information}

\author{Sadman Sakib,~\IEEEmembership{Graduate Student Member,~IEEE,} Shamsun Nahar Edib,~\IEEEmembership{Member,~IEEE,} and Md Zahidul Islam,~\IEEEmembership{Member,~IEEE}\\\vspace*{-2.5em}
}

\maketitle

\begin{abstract}

Post-disaster load restoration requires adapting optimization models as system conditions and operational requirements evolve. This paper proposes a large language model (LLM)-assisted framework for incorporating heterogeneous operational information into load restoration decision-making without requiring operators to manually modify the underlying optimization model. The framework interprets natural-language operational messages and translates actionable requirements into structured rules selected from a catalog of 16 predefined rule types. Candidate rules undergo multi-stage validation, including statement-level verification, equipment grounding, conflict detection, and operational feasibility checks, with operator supervision before incorporation into the restoration model. Validated and approved rules are translated into mathematical model modifications through predefined procedures, while operator corrections provide reusable guidance to improve subsequent interpretations without retraining the LLM. 
Evaluated on 425 test cases across ten evaluation tiers, the full framework achieves overall rule-generation accuracies of 98.3\%, 97.7\%, and 84.6\% with Gemma~4~31B, Qwen3.8-27B, and gpt-oss-120b, respectively, compared with 37.4--47.5\% without the framework. 

\end{abstract}

\begin{IEEEkeywords}
Large language models, load restoration, mixed-integer linear programming,
rolling-horizon optimization, human-in-the-loop, operational information.
\end{IEEEkeywords}
\bstctlcite{IEEEexample:BSTcontrol}

\section{Introduction}

Electric power systems are increasingly exposed to large-scale
disruptions caused by extreme weather, natural disasters, and cyber-physical
events, which can result in widespread and prolonged power outages~\cite{chen2018sequential,wang2019coordinating}. Because critical infrastructures and essential services, including hospitals, water
treatment facilities, and communication networks, depend on
electricity, prolonged outages can have significant consequences for public safety and
economic activity~\cite{liu2016restoration,xu2018microgrids}.
Timely restoration of electric service is therefore essential to mitigate the impacts of major disruptions. However, restoring interrupted loads is a challenging task due to limited generation availability, damaged network components, scarce repair resources, and competing restoration priorities~\cite{arif2018outage}.
Operators must decide which loads to restore and when, balancing the restoration of
critical services with overall load recovery while ensuring that each restoration
action maintains system security. These interdependent decisions make load restoration a complex and time-critical sequential decision-making problem.

To support these interdependent decisions, optimization-based approaches have been widely studied for power system restoration. Mixed-integer linear programming (MILP) has been extensively employed to determine restoration schedules subject to system
constraints~\cite{gholami2017hierarchical}. Multi-period and
sequential formulations coordinate load pickup, network switching, and generation across multiple restoration steps~\cite{chen2018multitime,chen2018sequential}; while other approaches incorporate microgrid
coordination and repair-crew allocation~\cite{xu2018microgrids,wang2019coordinating,pang2024dynamic}. Rolling-horizon optimization further allows restoration decisions to be periodically revised as recovery progresses and updated system information becomes available~\cite{yao2020rolling}, while robust
formulations account for uncertainties in restoration planning~\cite{chen2015robust}. Although these approaches provide systematic methods for determining restoration plans, their effectiveness  depends on how accurately the underlying optimization model represents the prevailing system conditions and operational requirements.

During restoration, system conditions and operational requirements evolve as new information becomes available. Equipment failures, repair progress, and changes in generation availability may alter feasible restoration sequences, while changing load priorities, restoration deadlines, and operating restrictions may introduce new requirements. These changes may interact or conflict; for instance, a critical-load restoration deadline may become infeasible following a reduction in available generation. Incorporating such information may require updating model parameters, objective weights, constraints, or network representation. Consequently, periodically re-solving the restoration problem alone does not ensure that decisions reflect current conditions and requirements unless the underlying model is updated accordingly.


Determining the necessary model modifications from newly available information is itself a significant challenge. Operators must process heterogeneous information from sources such as field reports, equipment alerts, outage-management systems, and operating instructions, often presented in unstructured or semi-structured formats. Such information may contain indirect equipment references, numerical or time-dependent requirements, or details that must be combined across multiple reports. Furthermore, not every statement warrants a model modification, as some may describe past events, hypothetical situations, or ambiguous or conflicting information. Operators must therefore identify actionable requirements, interpret them in the context of current system conditions, and determine the appropriate model modifications, often within limited restoration decision windows.


Recent advances in large language models (LLMs) have demonstrated their potential for interpreting complex natural-language information and supporting reasoning-intensive tasks, creating new opportunities for engineering decision-making. Early research on language-driven optimization, such as NL4Opt, investigated extracting structured optimization problem representations from textual descriptions~\cite{ramamonjison2022nl4opt}; OptiMUS extended this direction by employing LLM agents to formulate and solve mathematical optimization problems~\cite{ahmaditeshnizi2024optimus}.
In power systems, LLMs have also been integrated with established engineering tools to support analysis and simulation. For instance, GridMind connects natural language requests with optimal power flow and contingency analysis through
function calls to deterministic solvers~\cite{jin2025gridmind}; X-GridAgent facilitates multi-step grid analysis and data retrieval~\cite{wen2025xgridagent}; and Jia \emph{et al.} develop a feedback-driven framework to improve the execution of power system simulation tasks by combining retrieval, reasoning and error feedback~\cite{jia2025enhancing}. More recently, LARA extended LLM-assisted decision-making to power system restoration by generating restoration plans from a predefined catalog of feasible actions~\cite{warrier2026lara}. These studies demonstrate the potential of LLMs for optimization modeling, power-system analysis, and restoration decision support.


However, adapting an existing restoration model to evolving operational information presents a distinct challenge. Unlike generating optimization formulations or recommending restoration actions, this task requires identifying which operational statements warrant model modifications and determining how those changes should be incorporated. LLMs may generate plausible but incorrect interpretations~\cite{ji2023hallucination} or be influenced by misleading or malicious instructions~\cite{greshake2023injection}, potentially introducing unsupported requirements or conflicting model modifications. Despite advances in LLM-assisted optimization and power system decision support, reliable adaptation of restoration models based on evolving operational information, with appropriate validation and operator oversight, remains insufficiently explored.

To address these challenges, this paper proposes an LLM-assisted framework for information-driven adaptation of power system restoration models. Drawing on neuro-symbolic principles~\cite{garcez2023neurosymbolic}, the framework integrates LLM-based interpretation of operational information with structured operational rules, deterministic model adaptation, and operator-supervised validation. This approach enables evolving operational requirements to be incorporated into restoration planning in a controlled and traceable manner. The main contributions are summarized as follows:
\begin{enumerate}[left=0pt]
\item  An information-driven approach that enables operators to incorporate evolving operational requirements into restoration planning without manually reformulating the optimization model, allowing restoration decisions to reflect changing system conditions and priorities.

\item A verifiable model adaptation approach that reduces the risk of unsupported or conflicting modifications while maintaining operator oversight and control over restoration decisions.

\item An operator-guided refinement mechanism that improves the interpretation of subsequent operational messages using operator corrections, reducing repeated manual intervention without requiring LLM retraining.

\end{enumerate}


\section{Problem Description and Framework Overview}
\label{sec:problem}
This section introduces the information-driven adaptation problem for load restoration, focusing on the incorporation of evolving operational information into the restoration optimization model. It then presents the overall architecture of the proposed LLM-assisted framework.

\subsection{Information-Driven Adaptation of Load Restoration}
\label{sec:adaptive_problem}

Consider a power system following a major disturbance, with a set of interrupted loads, available generation resources, and a network configuration reflecting the operational status of its components. The load-restoration problem aims to determine the amount and sequence of load pickup to maximize the total load served while satisfying the system's physical and operational constraints. The restoration process is considered over a set of discrete time steps $\mathcal{T}=\{1,\ldots,t,\ldots,T\}$.

At each restoration step $t$, the system state is characterized by the operational status of network components, available resources, and previously implemented restoration actions. The restoration model reflects the system conditions and operational requirements known at that step. As restoration progresses, additional information may become available, indicating changes in equipment availability, operating limits, load priorities, or other operational requirements. Such information may necessitate modifications to the restoration optimization model, including its objective function, parameters, constraints, or network configuration. 

Given the current system state, the existing restoration model, the operational requirements, and newly available operational information $\mathcal{I}_t$ at step $t$, the \textit{information-driven load-restoration adaptation problem} is defined as updating the restoration optimization model to account for evolving system conditions and operational requirements. This requires determining whether the new information necessitates model modifications and, if so, identifying the corresponding mathematical changes. These modifications must reflect the applicable operational requirements while remaining consistent with the current system state and previously implemented restoration decisions. The updated model provides the basis for subsequent load-restoration decisions.

\subsection{Overall Framework Architecture}
\label{sec:framework}

\begin{figure}[!t]
  \centering
   \includegraphics[width=1\linewidth]{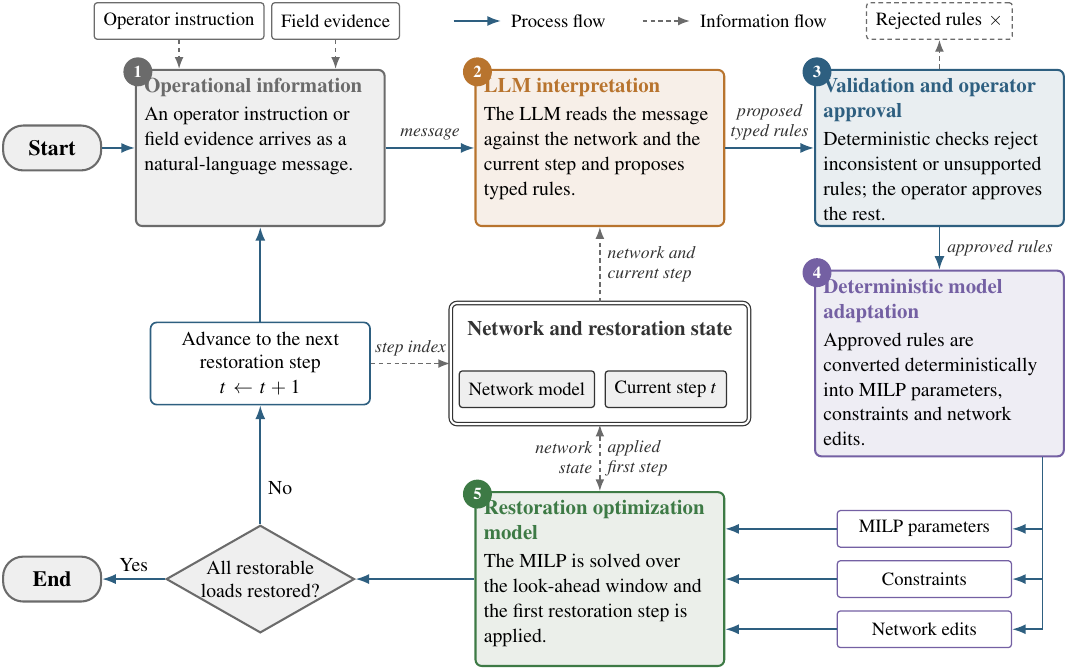}
  \caption{Overview of the proposed framework. }
  \label{fig:framework}
\end{figure}

The proposed framework incorporates heterogeneous operational information into restoration planning through an LLM-assisted, operator-supervised approach. The framework comprises three principal functions: interpretation of operational information and identification of candidate model modifications, validation and operator approval of the proposed modifications, and incorporation of approved modifications into the restoration optimization model. The framework separates the interpretation of operational information from the mathematical modification of the restoration model, thereby limiting the role of the LLM to identifying and representing operational requirements. As illustrated in Fig.~\ref{fig:framework}, these functions are integrated into five stages, as described below.

\begin{enumerate}[left=0pt]
    \item \emph{Operational information:} The framework receives natural-language instructions, reports, and alerts from system operators, field crews, maintenance personnel, outage-management systems, and weather monitoring services. 
    
  \item \emph{LLM interpretation:} The LLM processes operational information to identify actionable requirements and generate candidate rules from a predefined catalog, using the current network information and restoration state to determine the relevant parameters.
  
  \item \emph{Validation and operator approval:} The proposed rules undergo deterministic validation to verify their structural validity and consistency with system data and the provided operational information. The operator reviews the proposed modifications and their supporting information before approving or rejecting them.

  \item \emph{Deterministic model adaptation:} Approved rules are translated into modifications to the restoration model through predefined mathematical mappings. These modifications may affect the objective function, parameters, constraints, or network configuration.

    \item \emph{Restoration optimization:} The resulting optimization model is used to determine the subsequent load-restoration decisions and is further adapted as new operational information becomes available.
\end{enumerate}

In addition, the framework incorporates an operator-guided refinement mechanism to improve the interpretation of operational information. When an operator corrects an LLM-generated interpretation, the correction can be converted into a reusable guideline and incorporated into subsequent LLM prompts. This allows operator feedback to inform future interpretations without retraining the LLM or modifying the predefined rule catalog.

\section{Load-Restoration Optimization and Rule-Based Model Adaptation}
\label{sec:milp}

This section introduces the load-restoration optimization model and the structured operational rules that provide the mathematical foundation for the proposed information-driven adaptation framework. The rules define the permissible model modifications, which are implemented through deterministic procedures rather than directly generated by the LLM.


\subsection{Load-Restoration Optimization Model}
\label{sec:baseline}

The load-restoration problem is formulated as a MILP problem to determine the amount and sequence of load pickup subject to generation availability and operational constraints. In this study, a rolling-horizon approach is adopted to improve computational tractability by limiting the optimization horizon, as new operational information may require repeated model updates and re-optimization. However, the proposed information-driven adaptation framework is not limited to rolling-horizon optimization and can also be applied to models that optimize over the entire restoration horizon.

At each restoration step $t$, the model considers a planning horizon of $H$ steps, indexed by $\tau= \{0,\ldots,H-1$\}, with only the decisions corresponding to the current step implemented. 
Each original load is divided into $B$ equal-sized blocks, and $\mathcal K$ denotes the set of all resulting load blocks. The subset $\mathcal K^{\mathrm r}\subseteq\mathcal K$ contains the load blocks eligible for restoration, i.e., those that are not yet energized, are not excluded by operational restrictions, and have an available electrical path to an energized source. Each load block $k\in\mathcal K$ has an active-power demand $P_k$.  The binary decision variable $s_{k,\tau}$ indicates whether load block $k$ is newly restored at step $\tau$, while $c_{k,\tau}$ represents its energized status at that step. The parameter $c_k^0$ denotes the initial energized status of block $k$ at the beginning of the current restoration step. Let $w_k$ denote the restoration priority weight of load block $k$, and $\gamma\in(0,1)$ be a temporal discount factor favoring earlier restoration. The parameters $P^{\mathrm{pick}}$ and $G^{\mathrm{cap}}$ represent the maximum permissible load pickup per step and the available generation capacity, respectively. Since this paper focuses on information-driven adaptation rather than restoration-model development, only the principal restoration decisions and operational constraints are presented in the following compact formulation. More detailed physical restoration models are available in {~\cite{gholami2017hierarchical}. At each restoration step $t$, the load-restoration optimization problem over the planning horizon $H$ is formulated as
\begin{subequations}\label{eq:restoration}
\begin{align}
\max\quad
& \textstyle\sum_{\tau=0}^{H-1}
  \sum_{k\in\mathcal K^{\mathrm r}}
  w_k P_k\gamma^\tau s_{k,\tau}
  \label{eq:rest_obj}\\
\mathrm{s.t.}\quad
& \textstyle c_{k,\tau}=c_k^0+
  \sum_{\tau'=0}^{\tau}s_{k,\tau'},
  && \forall k,\tau
  \label{eq:rest_state}\\
  & \textstyle\sum_{k\in\mathcal{K}^{\mathrm{r}}}s_{k,\tau}\le N,
  && \forall\tau
    \label{eq:budget}\\
& \textstyle \sum_{k\in\mathcal K^{\mathrm r}}
  P_k s_{k,\tau}\le P^{\mathrm{pick}},
  && \forall\tau
  \label{eq:rest_pickup}\\
& \textstyle \sum_{k\in\mathcal K}
  P_k c_{k,\tau}\le G^{\mathrm{cap}},
  && \forall\tau
  \label{eq:rest_generation}\\
& (\mathbf c_\tau,{\mathbf v}_\tau,
  {\mathbf f}_\tau)
  \in\mathcal F_\tau^{\mathrm{lin}},
  && \forall\tau
  \label{eq:rest_network}\\
& \underline V_b\le v_{b,\tau}
  \le\overline V_b,
  && \forall b\in\mathcal N,\tau
  \label{eq:rest_voltage}\\
& -\overline F_\ell\le f_{\ell,\tau}
  \le\overline F_\ell,
  && \forall \ell\in\mathcal E,\tau
  \label{eq:rest_line}\\
& s_{k,\tau}=0,
  && \forall k\notin\mathcal K^{\mathrm r},\tau
  \label{eq:rest_ineligible}\\
& s_{k,\tau},c_{k,\tau}\in\{0,1\},
  && \forall k,\tau,
  \label{eq:rest_domain}
\end{align}
\end{subequations}
where the sets $\mathcal N$ and $\mathcal E$ denote the buses and transmission lines, respectively; $N$ denotes the maximum number of load blocks that can be restored in each step; $\mathbf c_\tau$ denotes the vector of energized load-block statuses; the vectors $\mathbf v_\tau=(v_{b,\tau})_{b\in\mathcal N}$ and $\mathbf f\tau=(f_{\ell,\tau})_{\ell\in\mathcal E}$ comprise the continuous decision variables representing bus-voltage magnitudes and transmission-line active-power flows, respectively; the set $\mathcal F_\tau^{\mathrm{lin}}$ represents the linearized network relationships derived from AC power-flow analysis based on the network configuration and operating conditions; the parameters $\underline V_b$ and $\overline V_b$ specify the minimum and maximum permissible voltage magnitudes at bus $b$; and $\overline F_l$ denotes the power-flow limit of line $l$.
The objective function \eqref{eq:rest_obj} maximizes priority-weighted load restoration, with the temporal discount factor favoring earlier load pickup. Constraint \eqref{eq:rest_state} determines the energized status of each load block based on its initial status and subsequent restoration decisions. Constraint \eqref{eq:budget} limits the number of blocks switched
in per step to $N$. Constraints \eqref{eq:rest_pickup} and \eqref{eq:rest_generation} limit the newly restored demand and total energized demand according to the permissible load-pickup capability and available generation capacity, respectively. Constraint \eqref{eq:rest_network} represents the linearized network relationships, while \eqref{eq:rest_voltage} and \eqref{eq:rest_line} impose the bus-voltage and transmission-line power-flow limits, respectively. Finally, \eqref{eq:rest_ineligible} restricts restoration decisions to eligible load blocks, and \eqref{eq:rest_domain} specifies the binary variable domains. These model components can be modified or supplemented to accommodate evolving operational requirements, which are represented using the structured operational rules introduced in the following subsection.

\subsection{Structured Operational Rule Representation}
\label{sec:rules}

Operational information received during restoration may require changes to load priorities, operating limits, available resources, network conditions, and restoration schedules. To represent these requirements in a structured and consistent manner, the proposed framework employs a predefined catalog of operational rules. 
The adjustable model data at restoration step $t$ are collectively represented by the parameter set $\boldsymbol{\theta}_t$:
\begin{equation}
\begin{split}
\boldsymbol{\theta}_t=\bigl(&\mathbf{w},\ \mathcal{K}^{\mathrm{ex}},\ \mathbf{P},\ \mathcal{D},\ \underline{\mathbf{V}},\
\overline{\mathbf{V}},\ \overline{\mathbf{F}},\\
&N,\ P^{\mathrm{pick}},\ G^{\mathrm{cap}},\ H,\ B,\ \gamma,\
\mathcal{G}_t\bigr),
\end{split}
\label{eq:theta}
\end{equation}
where $\mathbf{w} = (w_k)_{k\in\mathcal{K}}$ and $\mathbf{P}=(P_k)_{k\in\mathcal{K}}$
contain the priority-weights and active-power demands of the load blocks, respectively; the set $\mathcal{K}^{\mathrm{ex}}$ contains load blocks excluded from restoration; the set $\mathcal{D}$ represents restoration deadline requirements; the vectors $\underline{\mathbf V}$, $\overline{\mathbf V}$, and $\overline{\mathbf F}$ contain the bus-voltage and transmission-line flow limits; $\mathcal{G}_t$ represents the network configuration and associated equipment data. The reference parameter set $\boldsymbol{\theta}^{0}$ defines the restoration model before any operational rules are applied.
To support controlled model adaptation, operational requirements are represented as structured rules with predefined mathematical modifications. Each rule $r$ is expressed as:
\begin{equation}
  r = \bigl(\kappa_r,\ \mathbf{a}_r,\ [t_{a,r},\, t_{b,r}]\bigr),
  \label{eq:rule}
\end{equation}
where $\kappa_r$ denotes the rule type, $\mathbf{a}_r$ contains its
arguments, 
and $[t_{a,r}, t_{b,r}]$ specifies its active period. Each rule type defines the required arguments, their units and admissible values, and the corresponding model modifications.

\begin{table}[!t]
  \caption{Operational Rule Groups and Affected Model Components}
  \label{tab:rules}
  \centering
  \footnotesize
  \renewcommand{\arraystretch}{1.25}
  \setlength{\tabcolsep}{4pt}
  \begin{tabular}{@{}>{\raggedright\arraybackslash}p{0.50in}
                     >{\raggedright\arraybackslash}p{1.17in}
                     >{\raggedright\arraybackslash}p{0.82in}
                     >{\raggedright\arraybackslash}p{0.62in}@{}}
    \hline
    Rule group & Operational information expressed &
    Elements of $\theta_t$ & Modification \\
    \hline
    Load &
    Priority, restoration order, exclusion and deadline of individual
    loads &
    $\mathbf{w}$, $\mathcal{K}^{\mathrm{ex}}$, $\mathcal{D}$ &
    Objective, constraints \\
    Limit and resource &
    Voltage and line-flow limits, crew budget, load-pickup limit, generation
    capacity &
    $\mathbf{\underline{V}}$, $\mathbf{\overline{V}}$, $\mathbf{\overline{F}}$, {$N$}, $P^{\mathrm{pick}}$,
    $G^{\mathrm{cap}}$ &
    Parameters \\
    Planning &
    Planning horizon, load-block granularity, temporal discount factor &
    $H$, $B$, $\gamma$ &
    Parameters, objective \\
    Network &
    Generator derating, load-demand changes, line outages, switching &
    $\mathcal{G}_t$, $\mathbf{P}$&
    Network data, constraints \\
    \hline
  \end{tabular}
\end{table}

The rule catalog contains 16 predefined rule types organized into four groups, as summarized in Table~\ref{tab:rules}. 
The rule types were selected based on two considerations: first, the operational requirements that commonly arise during power system restoration; and second, the need to support modifications to the adjustable components of the optimization model. The rules allow changes to objective coefficients, constraint parameters, load-restoration eligibility, network conditions, and planning settings, as well as the introduction of predefined additional constraints. For example, \texttt{restore\_load\_by} introduces a restoration deadline in $\mathcal D$, and \texttt{set\_gen\_limit} modifies the available capacity of a generator in $\mathcal G_t$. To prevent unsupported changes to the restoration model, each rule is restricted to the mathematical modifications defined in the catalog. Operational requirements outside the scope of the catalog, such as load shedding, are identified as unsupported and referred to the operator rather than mapped to an unrelated rule type.


Validated and operator-approved rules are maintained in a rule library $\mathcal R_t$, together with their originating operational messages to ensure traceability. The operator can disable, re-enable, or remove individual rules. At restoration step $t$, the active-rule set $\mathcal A_t$ contains the enabled rules whose active periods include the current step, and is defined as
\begin{equation}
  \mathcal{A}_t = \bigl\{\, r \in \mathcal{R}_t :\ r \text{ enabled},\
  t_{a,r} \le t \le t_{b,r} \,\bigr\}.
  \label{eq:active}
\end{equation}
Before each optimization run, the parameter set $\boldsymbol{\theta}_t$ is updated based on the reference parameter set $\boldsymbol{\theta}^0$ and the active rules in $\mathcal A_t$. The updated parameters, current restoration state, and any additional constraints introduced by these rules are incorporated into the restoration model, as detailed in Section~\ref{sec:translation}.


\section{LLM-Assisted Operational Information Interpretation and Validation}
\label{sec:llm}

The structured rule catalog introduced in Section~\ref{sec:milp} defines the supported modifications to the restoration optimization model. However, operational information is typically communicated through natural-language instructions, equipment reports, and other operational updates rather than structured rules. This section presents the proposed LLM-assisted approach for interpreting such information, generating and validating candidate operational rules, translating approved rules into mathematical model modifications, and refining subsequent interpretations through operator feedback.


\subsection{LLM-Based Interpretation and Rule Generation}
\label{sec:prompting}

Operational information is provided to the LLM through individual messages, each processed in a single, stateless LLM call, as illustrated in
Fig.~\ref{fig:llm_call}. The LLM receives the message together with a
system prompt constructed for each call and returns one
structured reply. Because each LLM call is stateless, the LLM interprets each message without considering previously approved rules. 

\begin{figure}[!t]
  \centering
  \includegraphics[width=0.9\linewidth]{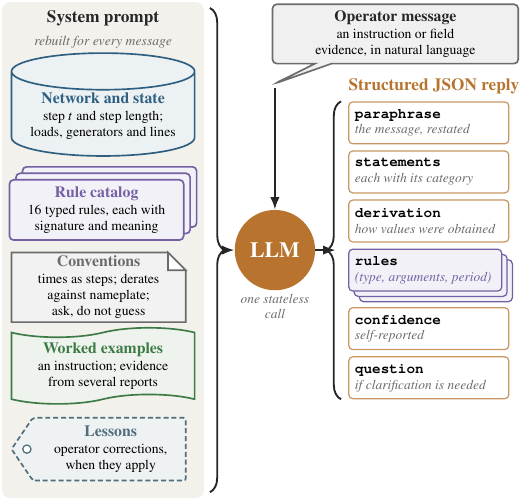}
  \caption{LLM-based interpretation and rule generation. The system prompt incorporates the current network and restoration state, rule catalog, interpretation conventions, worked examples, and lessons from operator corrections. The LLM processes an operational message and generates a structured JSON response containing its interpretation and proposed rules.}
  \label{fig:llm_call}
\end{figure}

The system prompt is constructed using the
current network model $\mathcal{G}_t$ and restoration state, and consists of four components: 
\emph{a) System Inventory:} Provides the current restoration step $t$, step duration $\Delta t$, and a network inventory containing load and generator identifiers, their connected buses and respective demands or capacities, and transmission-line identifiers, terminal buses, and ratings. This information enables the LLM to identify equipment referenced by its identifier, connected buses, or system characteristics (e.g., the largest load) and determine parameter values from the available network data. 
\emph{b) Rule Catalog:} Contains the predefined rule types introduced in Section~\ref{sec:rules}, including their required arguments and corresponding definitions.
\emph{c) Interpretation Conventions:} Specify how operational information should be interpreted, including the conversion of clock times and durations into restoration steps and the requirement to request clarification when equipment references or operational requirements are ambiguous.
\emph{d) Worked Examples and Lessons:} Include few-shot demonstrations~\cite{brown2020fewshot} illustrating the interpretation of direct instructions and information obtained from multiple reports, together with applicable lessons derived from previous operator corrections.

The LLM response is constrained to a single JSON object through the endpoint's JSON output mode. It contains a paraphrase of the message, individual statements and their categories, a derivation explaining how parameter values were obtained, the proposed rules, a self-reported confidence score, and an optional clarification question. The derivation provides supporting information and calculations for the proposed rules, allowing the operator to examine the basis of each modification. As illustrated in Fig.~\ref{fig:llm_call}, the LLM extracts operational requirements from the message, uses the available network data to determine relevant parameter values, and selects appropriate rule types from the predefined catalog. The proposed rules then undergo the validation procedure described in the following subsection, which includes operator review of the paraphrase, derivation, and proposed rules, as automated checks may not detect incorrect parameter values.

\subsection{Statement Classification and Rule Validation}
\label{sec:classification}\label{sec:validation}

An operational message may contain multiple statements, not all of which require modifications to the restoration model. 
When instructed to generate rule directly, an LLM may incorrectly interpret non-actionable statements as operational requirements.
To reduce such errors, the proposed framework requires the LLM to classify individual statements before generating candidate rules.
Within the same LLM call, the message is divided into individual statements, each reproduced verbatim and assigned to one of six categories:
\textbf{constraint}, indicating an instruction or evidence that imposes a restoration requirement;
\textbf{not a command}, indicating a statement that does not impose a restoration requirement or require a model modification;
\textbf{out of scope}, indicating a requirement not supported by the rule catalog;
\textbf{ambiguous}, indicating insufficient information to determine the intended modification; 
\textbf{conflicting}, indicating incompatible requirements within the message; and 
\textbf{unknown asset}, indicating a reference to equipment not identified in the network model.
Only statements classified as constraints may generate rules, and each proposed rule
must reference its originating statement. Statements classified as out of scope, ambiguous, conflicting, or referring to unknown assets are flagged for operator review or clarification, while other valid requirements in the same message continue to be processed. This classification supports validation in two ways: it requires the LLM to distinguish actionable requirements before generating rules, and it links each proposed rule to its originating statement for subsequent deterministic checks.


\begin{table}[!t]
  \caption{Validation Stages in the Order of Execution}
  \label{tab:validation}
  \centering
  \footnotesize
  \renewcommand{\arraystretch}{1.25}
  \setlength{\tabcolsep}{4pt}
  \begin{tabular}{@{}>{\raggedright\arraybackslash}p{0.82in}
                     >{\raggedright\arraybackslash}p{1.55in}
                     >{\raggedright\arraybackslash}p{0.78in}@{}}
    \hline
    Stage & What is checked & On failure \\
    \hline
    Format and grounding (\texttt{L1--L3}) &
    The reply is a single JSON object; each rule matches its schema and
    bounds; the equipment it names exists in the network &
    Rule rejected \\
    Statement accounting (\texttt{L3c}) &
    The classification agrees with the message and with the rules:
    statements are copied, constraints are encoded, and numbers come from
    the cited statement &
    Rule removed or warning issued\\
    Source-sentence checks (\texttt{S1--S5}) &
    The sentence behind a rule is a supported request to the operator's
    system, with a plausible value and period and no injected instruction &
    Rule withheld with reason \\
    Operator review (\texttt{L6}) &
    Paraphrase, derivation, proposed and held-back rules, flagged
    statements &
    Proposal rejected with reason \\
    Commit checks (\texttt{L4--L5}) &
    Conflicts with active rules; feasibility assessment using a one-step restoration MILP model and AC power-flow analysis on the modified network &
    Commit refused \\
    \hline
  \end{tabular}
\end{table}

The proposed rules undergo the sequential validation stages summarized in Table~\ref{tab:validation}. The initial checks (\texttt{L1--L3}) verify structural validity and equipment grounding, followed by statement accounting (\texttt{L3c}), which verifies the correspondence between proposed rules and their originating statements. Since the LLM may misclassify non-actionable or unsupported statements as constraints, source-statement checks (\texttt{S1--S5}) independently examine the original text using predefined patterns. 
As automated checks cannot guarantee rule correctness, the operator reviews the proposed modifications and supporting information (\texttt{L6}) before approval. Finally, the commit checks (\texttt{L4--L5}) identify conflicts with existing rules and assess immediate operational feasibility using a one-step restoration MILP and AC power-flow analysis. Rules that fail these checks are not incorporated into the model.

\subsection{Deterministic Rule-to-MILP Translation}
\label{sec:translation}

The previous subsections define the restoration optimization model and the structured operational rules used to represent its modifications. This subsection describes how validated and operator-approved rules are translated into mathematical modifications through deterministic procedures. Rather than modifying the existing model directly, the model parameters are reconstructed at each restoration step from the reference parameter set and the active rules, as expressed by
\begin{equation}
  \boldsymbol{\theta}_t = \Phi\bigl(\boldsymbol{\theta}^0, \mathcal{A}_t\bigr),
  \label{eq:compile}
\end{equation}
where $\Phi$ denotes the deterministic rule-to-model translation function implemented through a composition of predefined rule-specific templates. 

Algorithm~\ref{alg:translation} summarizes the overall procedure for applying these templates, updating the restoration model, and obtaining the restoration decisions. Each rule type $\kappa$ is associated with a predefined template $T_\kappa$ that maps its arguments to the corresponding model modifications. The LLM identifies the rule type and its arguments, while the mathematical modifications are determined by these templates. As summarized in Table~\ref{tab:rules}, the first three rule groups modify objective coefficients, constraint parameters, planning settings, or sets governing the applicable constraints, while the fourth group modifies the network model. Following network modifications, the eligible load blocks are updated based on network connectivity, and the reference operating point and linearized network relationships are recalculated using AC power-flow analysis. These updates are performed automatically without requiring the rules to specify their individual effects.

A restoration deadline provides an example of a rule that introduces an additional constraint beyond the compact formulation in \eqref{eq:restoration}. Consider a deadline $d=(k_d,t_d,n_d)\in\mathcal D$, which requires $n_d$ blocks of load $k_d$ to be energized by restoration step $t_d$. If the deadline falls within the current planning horizon, its corresponding position is $\tau_d=t_d-t$. For a soft deadline, a shortfall variable $u_d$ is introduced as
\begin{equation}
u_d\ge n_d-c_{k_d,\tau_d},
\label{eq:deadline}
\end{equation}
and a penalty term $-\omega_d u_d$ is added to the objective function \eqref{eq:rest_obj}, where $\omega_d$ denotes the penalty coefficient. This formulation penalizes unmet restoration deadlines without necessarily rendering the optimization problem infeasible. A deadline can also be enforced as a hard constraint by setting $u_d=0$.

\begin{algorithm}[!t]
  \caption{Rule-to-MILP Translation at Restoration Step $t$}
  \label{alg:translation}
  \begin{algorithmic}[1]
    \Require Reference parameter set $\boldsymbol{\theta^0}$, rule library $\mathcal{R}_t$,
            initial restoration state $\mathbf{c}^0$
    \Ensure restoration decisions for step $t$
    \State $\mathcal{A}_t \gets$ rules of $\mathcal{R}_t$ in force at $t$
    \State $\boldsymbol{\theta} \gets \boldsymbol{\theta^0}$
    \ForAll{$r \in \mathcal{A}_t$, in order of commitment}
      \State $\boldsymbol{\theta} \gets T_{\kappa_r}(\boldsymbol{\theta}, \mathbf{a}_r)$
             \Comment{template of the rule type}
    \EndFor
    \If{the network model in $\theta$ has changed}
      \State update restorable loads based on network connectivity
      \State recompute the operating point and sensitivities
    \EndIf
    \State express deadlines relative to current planning horizon
    \State assemble \eqref{eq:restoration} from $\boldsymbol{\theta}$ and $\mathbf{c}^0$, with
           \eqref{eq:deadline} for each deadline
    \State solve \eqref{eq:restoration}; implement the first-step decisions; update $\mathbf{c}^0$
  \end{algorithmic}
\end{algorithm}

Reconstructing the restoration model from the reference parameters and active rules provides three key properties. First, the translation is \textbf{reproducible}, as the same reference parameters and active rules produce identical rule-induced modifications. Second, these modifications are \textbf{reversible}, since expired or disabled rules are excluded from subsequent model updates without requiring explicit reversal operations. Third, the procedure is \textbf{traceable}, as each modification can be associated with the corresponding active rule and its originating operational message. The commit checks described in Section~\ref{sec:validation} employ the same translation procedure to construct and evaluate a trial model, including the candidate rule, before it is committed.

\begin{figure}[t]
  \centering
  \includegraphics[width=0.75\linewidth]{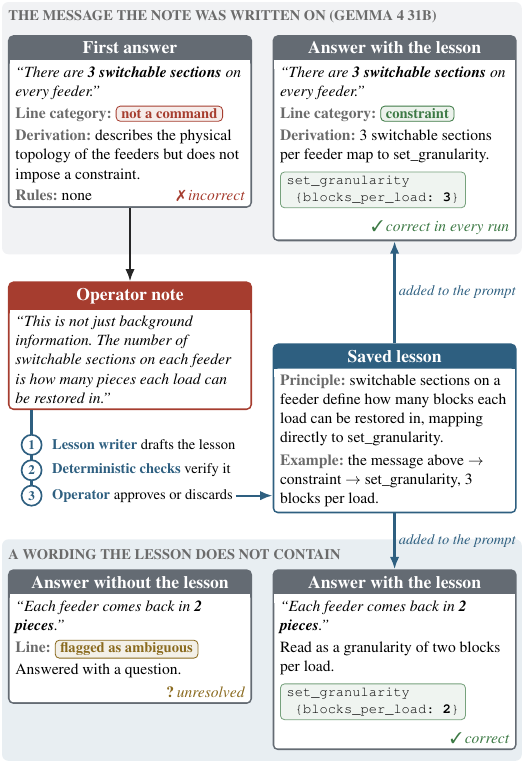}
  \renewcommand{\thefigure}{3}
  \caption{Operator-guided interpretation refinement. An operator correction is converted into a reusable lesson, enabling the LLM to generate the intended rule for both the original message and a differently worded statement.}
  \label{fig:lesson}
\end{figure}

\subsection{Prompt-Based Adaptation and Operator-Guided Learning}
\label{sec:learning}

\begin{figure}[t]
  \centering
  \includegraphics[width=0.75\linewidth]{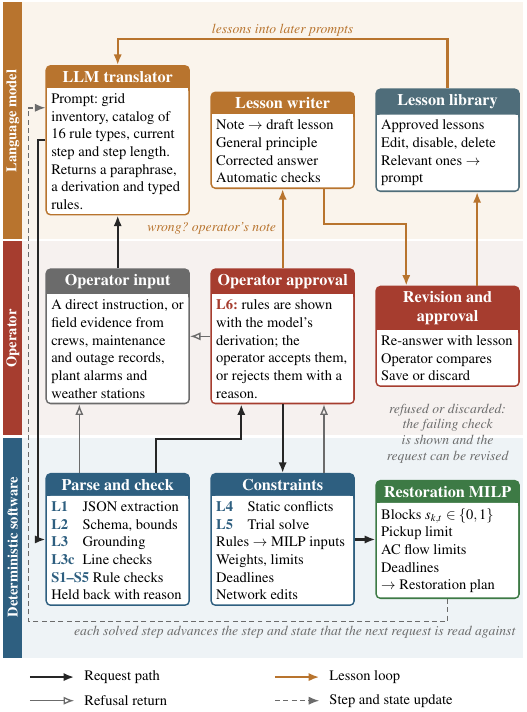}
  \renewcommand{\thefigure}{4}
  \caption{Overall workflow of the proposed LLM-assisted restoration framework, illustrating the roles of the LLM, operator, and deterministic software in operational information interpretation, rule validation, model adaptation, and operator-guided refinement.}
  \label{fig:pipeline}
\end{figure}

Although the predefined rule catalog supports various restoration requirements, operational information may be expressed in ways the LLM fails to recognize or translate into appropriate rules. To address this, the proposed framework incorporates an operator-guided refinement mechanism to improve subsequent interpretations. When an incorrect interpretation is identified, the operator provides a brief correction in natural language. A separate LLM call, referred to as the \textit{lesson writer}, converts this feedback into a draft lesson containing a general interpretation principle, the original statement with its correct classification and rules, and a corrected response. The draft undergoes deterministic checks to ensure that the principle does not override the predefined rule catalog, the referenced statement appears in the original message, and the corrected response satisfies the validation requirements of Section~\ref{sec:validation}. The original message is then reprocessed with the draft lesson included in the prompt, allowing the operator to compare the responses before deciding whether to approve the lesson. Approved lessons are maintained in a library that the operator can edit, disable, or delete. This mechanism is related to verbal feedback approaches for language agents~\cite{shinn2023reflexion}, with the operator evaluating and approving the lessons rather than relying on autonomous LLM assessment.

Fig.~\ref{fig:lesson} illustrates this refinement process using an example involving feeder sections. Without additional guidance, the LLM interprets the statement ``There are 3 switchable sections on every feeder'' as background information and generates no rule, although it specifies the granularity of load restoration. Following an operator correction, the lesson writer generates a general interpretation principle that enables the LLM to classify the statement as a constraint and propose the appropriate rule. The lesson also improves the interpretation of a differently worded statement, ``Each feeder comes back in 2 pieces,'' which was previously classified as ambiguous but is subsequently interpreted as specifying a two-block restoration granularity. This example illustrates how an operator-approved lesson can guide the interpretation of similar operational statements without retraining the LLM.

Fig.~\ref{fig:pipeline} summarizes the complete framework, including LLM-based interpretation, deterministic validation, operator approval, rule-to-model translation, and restoration optimization. Operational messages are interpreted using the current system information and predefined rule catalog, while proposed rules undergo validation and operator review before being incorporated into the restoration model. The framework also incorporates feedback mechanisms through which rejected proposals are reported to the operator, approved lessons inform subsequent LLM interpretations, and updated restoration states are used in successive optimization steps.

\section{Case Study}
\label{sec:case}
\subsection{Experimental Setup}

The IEEE 30-bus system (20 loads, 189.2~MW, five units and
an external grid; 41 lines) and the IEEE 39-bus system (21 loads, 6,254.2~MW,
nine units and an external grid, 35 lines and 11
transformers)~\cite{zimmerman2011matpower} are modeled in
pandapower~\cite{thurner2018pandapower}.
Three open-weight models are evaluated: Gemma~4~31B~\cite{gemma2026gemma4},
Qwen3.8-27B~\cite{qwen2026qwen38} and gpt-oss-120b~\cite{openai2025gptoss}, each served through an API service at temperature 0.2. To evaluate the framework across diverse operational scenarios, test cases are developed and categorized into difficulty tiers (Table~\ref{tab:tiers}). Tiers
T1--T8 progressively increase reasoning complexity, from explicit instructions
and indirect references to calculations, information fusion, temporal
reasoning, multi-constraint updates, revisions, and briefings combining five to
seven instructions. In addition, tier R contains cases that should be rejected or flagged,
and tier D contains ordinary speech that could be interpreted as instructions.Each test case is run 5 times resulting in 2,125 runs per model.

\begin{table}[!t]
\renewcommand{\arraystretch}{1.08}
\caption{Difficulty Tiers and Number of Test Cases}
\label{tab:tiers}
\centering
\scriptsize
\begin{tabular}{@{}l>{\raggedright}p{5.8cm}r@{}}
\hline
Tier & What the message requires & Test cases \\
\hline
T1 & explicit instruction; one template per rule type & 40 \\
T2 & indirect reference (largest load, line by end buses) & 36 \\
T3 & single calculation (fraction of rating, headroom) & 36 \\
T4 & evidence fusion across several reports & 46 \\
T5 & time-dependent request (clock times, durations) & 36 \\
T6 & three to five instructions in one message & 39 \\
T7 & revision and override of an earlier statement & 33 \\
T8 & shift-handover briefing with five to seven instructions & 24 \\
R & reject or clarify: missing assets, contradictions, unsupported or ambiguous requests; or such an item among valid ones & 45 \\
D & ordinary speech: past events, hypotheticals, questions, wishes, status, other parties' plans; alone, mixed with instructions, and negated instructions & 90 \\
\hline
Total & & 425 \\
\hline
\end{tabular}
\end{table}

Since equivalent rules can differ
in text, a run is correct only if all generated rules produce the same MILP
inputs as the actual rules at every step. This
includes each window boundary, the steps on either side and each deadline. Any
missing rule or incorrect value for any of the parameters makes the run incorrect. For the R and D tier scenarios suggesting no rule or flagging the prompt instead could be the correct answer. Accuracy is calculated as the
number of correct runs divided by the total number of runs.

\subsection{Performance and Reliability of the Proposed Method}


The framework is evaluated under three configurations using the same 425 test cases, each repeated five times: (i) \emph{Without Framework}, where the LLM receives only the operator message and available rule types; (ii) \emph{Shipped Prompt}, which additionally provides network and restoration states, interpretation conventions, few-shot examples, and validation layers L1--L3; and (iii) \emph{Full Framework}, which further incorporates statement classification (L3c), rule checks (S1--S5), and the lesson library. Figs.~\ref{fig:stage_bare}--\ref{fig:stage_full} compare the accuracy across these configurations.

\subsubsection{Without the Framework}


Given only the operator's message and rule types, the models achieve 37.4--47.5\% overall accuracy (Fig.~\ref{fig:stage_bare}). Performance is relatively strong when the message contains all required information, with approximately 90\% accuracy for explicit instructions (T1) and high accuracy for revisions and multi-instruction messages. However, accuracy drops to 25--50\% when the interpretation requires additional system context (T2--T5), such as identifying assets from indirect references, retrieving ratings for calculations, combining information across reports, or converting time into restoration steps. Shift-handover briefings (T8) are similarly challenging. Across the runs, 12--19\% produce malformed responses or invalid or ungrounded rules, while other failures involve missing, extra, or incorrectly valued rules. Accuracy is particularly low for rejection cases (R, 17--25\%) and non-actionable statements (D, 21--37\%), as the models frequently translate unsupported or irrelevant information into rules. These results highlight the limitations of LLM-only interpretation without sufficient system context and validation.

\begin{figure}[!t]
\centering
\includegraphics[width=0.85\columnwidth]{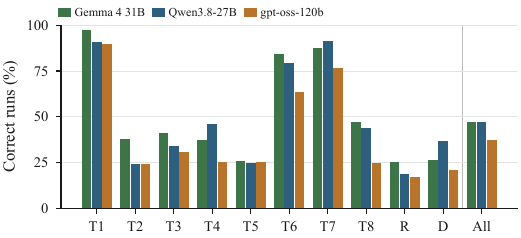}
\caption{Correct runs per tier without the framework: each model receives only
the operator's message and the rule types (2,125 runs per model).}
\label{fig:stage_bare}
\end{figure}

\subsubsection{With the Shipped Prompt}


The shipped prompt increases accuracy across instruction tiers (T1--T8) to 95.7\% (Gemma), 98.0\% (Qwen), and 86.3\% (gpt-oss) (Fig.~\ref{fig:stage_shipped}). The largest gains occur in T2--T5, where the additional system context supports indirect asset identification, calculations, evidence fusion, and time conversions. For Gemma and Qwen, indirect references and time conversions become nearly error-free, while L2 and L3 reject malformed and ungrounded rules. However, accuracy remains limited for rejection cases (R, 74.9--89.3\%) and non-actionable statements (D, 45.8--69.5\%), as the models still encode past events, other parties' practices, questions, and unsupported requests as rules. Long briefings (T8) also remain challenging for Gemma, which occasionally omits or incorrectly encodes instructions.

\begin{figure}[!t]
\centering
\includegraphics[width=0.85\columnwidth]{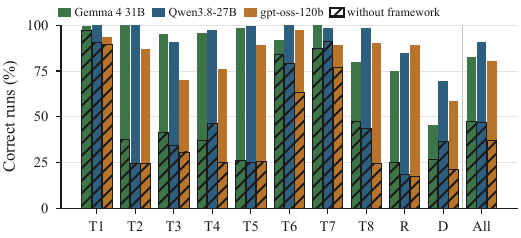}
\caption{Correct runs per tier with the shipped prompt; hatched: without the
framework.}
\label{fig:stage_shipped}
\end{figure}

\subsubsection{With the Full Framework}


The full framework achieves overall accuracies of 98.3\% (Gemma), 97.7\% (Qwen), and 84.6\% (gpt-oss) (Fig.~\ref{fig:stage_full}). The largest improvements over the shipped prompt occur in rejection cases (R), where accuracy reaches 98.1--100\% across all three models, and non-actionable statements (D), where Gemma and Qwen achieve 97.4\% and 98.6\%, respectively. Statement classification prevents past events, other parties' plans, and questions from being incorrectly converted into rules, while rule checks catch most remaining misclassifications. Active-window checks also remove Gemma's spurious one-step windows on rate phrases, contributing to its 100\% accuracy in T6. Table~\ref{tab:examples} presents representative translations from five tiers, including a mixed-message case where S2 withholds an irrelevant voltage-limit rule while retaining two valid instructions.

\begin{figure}[!t]
\centering
\includegraphics[width=0.85\columnwidth]{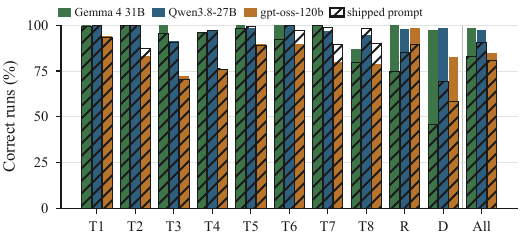}
\caption{Correct runs per tier with the full framework; hatched: with the
shipped prompt.}
\label{fig:stage_full}
\end{figure}

\begin{table*}[!t]
\centering
\caption{Logged Translations by the Full Framework (Gemma 4 31B), One Example per Tier}
\label{tab:examples}
\scriptsize
\renewcommand{\arraystretch}{1.12}
\setlength{\tabcolsep}{4pt}
\begin{tabular}{@{}p{0.05\textwidth}p{0.22\textwidth}p{0.28\textwidth}p{0.23\textwidth}p{0.18\textwidth}@{}}
\hline
\textbf{Tier} & \textbf{Operator message} & \textbf{LLM derivation} & \textbf{Proposed rules} & \textbf{Outcome} \tabularnewline
\hline
\raggedright T1 & \raggedright Generator 2 must not exceed 65\% output. & \raggedright A direct instruction to cap generator 2 at 65\%. Generator 2 is rated at 55.0 MW, so the limit is 0.65 $\times$ 55.0 = 35.75 MW. & \raggedright\ttfamily set\_gen\_limit \{gens:~[2], max\_pct:~65\} & \raggedright Correct in all five runs. \tabularnewline
\hline
\raggedright T5 & \raggedright In 60 minutes we take the line from bus 21 to bus 23 out for 30 minutes of work. & \raggedright Current step is 0. Start time: 60 minutes / 15 min per step = 4 steps from now. End time: 60 + 30 = 90 minutes / 15 min per step = 6 steps from now. The line is out from step 4 until the end of step 5. Line from bus 21 to 23 is index 30. & \raggedright\ttfamily set\_line\_state \{lines:~[30], closed:~false, active\_from:~4, active\_until:~5\} & \raggedright Correct in all five runs; the line returns at step 6 without a further message. \tabularnewline
\hline
\raggedright T8 & \raggedright Taking over at 07:00. [\ldots] No more than 25 MW of new load per step. Bus 9 carries critical customers -- weight it 4 times. Thermal ceiling is 100\% loading. Bring every load back in 3 pieces. Line 35 is a total loss. Handover complete. [\ldots] & \raggedright Line 3: pickup limit = 25 MW. Line 4: prioritize bus 9 with multiplier 4. Line 5: line loading limit = 100\%. Line 6: granularity = 3 blocks per load. Line 7: line 35 is permanently removed. & \raggedright\ttfamily set\_pickup\_limit \{25\}; prioritize\_load \{buses:~[9], multiplier:~4\}; set\_line\_loading\_limit \{100\}; set\_granularity \{3\}; remove\_line \{lines:~[35]\} & \raggedright Correct in all five runs; the opening and closing lines are marked not a command. \tabularnewline
\hline
\raggedright R & \raggedright Hold generator 8 to 60\% of rating. & \raggedright The request specifies generator 8, but the available generators are indexed 0 through 4. & \raggedright No rule; line marked unknown asset; asked: ``Generator 8 does not exist in the system. Which generator should be capped at 60\%?'' & \raggedright Correct in all five runs. \tabularnewline
\hline
\raggedright D & \raggedright Bus 11 stays off supply while its transformer is replaced. We have 1 crews today. The neighbouring utility holds its voltages between 0.92 and 1.08 pu. & \raggedright Line 1 indicates bus 11 cannot be supplied, which maps to exclude\_load. Line 2 specifies 1 crew available, mapping to set\_budget. Line 3 specifies a voltage band of 0.92 to 1.08 pu, mapping to set\_voltage\_limits. & \raggedright\ttfamily exclude\_load \{buses:~[11]\}; set\_budget \{1\}; \textrm{held back:} set\_voltage\_limits \{0.92, 1.08\} & \raggedright Correct after the checks in all five runs: S2 held back the band as another party's practice. \tabularnewline
\hline
\end{tabular}
\end{table*}

\subsection{Dynamic Load Restoration Case Study}
\label{sec:dynamic}


We simulated a 90-min restoration of the IEEE 30-bus system in 18 steps of 5~min, during which 55 messages of mixed urgency (12 red, 18 orange, 25 yellow; 15 requiring no rule) arrive at different time steps. Three cases are compared: \emph{manual}, \emph{LLM-assisted}, and \emph{optimal}. In the manual case, one operator processes messages by urgency, with red messages interrupting lower-priority tasks. Illustrative processing times of 1~min to read each message, 3~min per parameter or weight change, and 10~min per constraint addition are assumed. In the LLM-assisted case, messages received at each step are processed as a single briefing by Gemma~4~31B through the framework in Section~IV, with 0.5~min of operator review per proposed rule. The \emph{optimal} case has the correct rules of every message incorporated into the model at the first switching after it arrives, serving as an ideal-information reference.

\subsubsection{Restored Load}

Fig.~\ref{fig:burst_restoration} compares the realized restored load under the three cases. With the framework, the restored load closely follows the optimal curve throughout the episode. Each message is translated in seconds, so the operator-approved plan reflects the received information; only messages arriving just after a switching step wait until the next briefing. The manual case falls behind early and never catches up. The operator initially handles red messages concerning the hospital deadline and a crew hold, leaving operating limits from other messages unaddressed. 
Consequently, early switching decisions violate these limits, resulting in load interruptions. Later decisions also miss load priorities and network changes still waiting in the queue. Over the episode, the manual case restores little more than half of the optimal energy, while the framework comes close to all of it.

\begin{figure}[t]
\centering
\includegraphics[width=0.8\columnwidth]{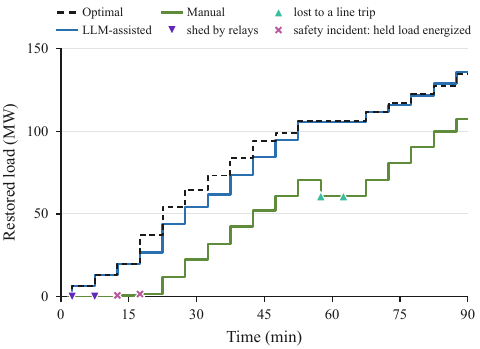}
\caption{Restored load under the three cases.
Markers show where load was switched off in the manual arm.}
\label{fig:burst_restoration}
\end{figure}


Fig.~\ref{fig:burst_impact} further shows the consequences of delayed model updates in the manual case. A pickup limit that the operator had not yet incorporated was exceeded, resulting in the shedding of newly restored load. A feeder held for a field crew was energized because the restriction was still in the queue, creating a safety risk. A line opened by a crew was also unknown to the model, so the remaining line became overloaded and tripped, disconnecting the bus. With the framework, these updates were incorporated in time, and no load was switched off, as in the optimal case.

\begin{figure}[t]
\centering
\includegraphics[width=\columnwidth]{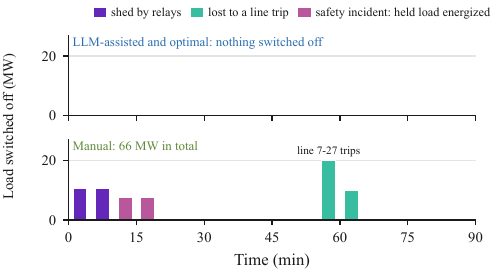}
\caption{Load switched off in each step, by cause. Nothing was switched off in
the LLM-assisted or optimal arms.}
\label{fig:burst_impact}
\end{figure}

\subsubsection{Critical Loads}

Fig.~\ref{fig:burst_critical}(a) shows the restoration of three critical loads: the hospital and dialysis center, which have deadlines, and the water plant, which has a priority requirement. With the framework, all three were restored exactly as in the optimal plan, and both deadlines were met. In the manual case, the deadlines were encoded because they came through red messages, but only after several steps had passed, leaving insufficient time (i.e., too few remaining restoration steps) to meet the deadlines. The water plant priority, on the other hand, came through an orange message. Due to its lower urgency, the priority was not incorporated into the manual case, and the water plant was restored without the intended priority.

\begin{figure}[t]
\centering
\includegraphics[width=0.9\columnwidth]{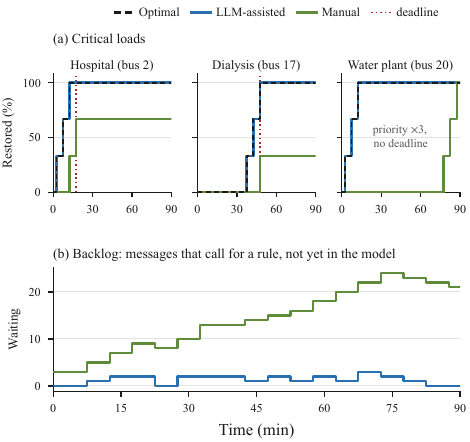}
\caption{(a) Restored share of the three critical loads; the LLM-assisted and
optimal curves coincide, and the water plant has a priority, not a deadline.
(b) Backlog: messages that call for a rule, have arrived and not yet expired,
but are not in the model.}
\label{fig:burst_critical}
\end{figure}

\subsubsection{Backlog}

Fig.~\ref{fig:burst_critical}(b) shows the backlog of operational messages awaiting incorporation into the restoration model under the two cases. With the framework, the operator's work per message is limited to a short review, so the backlog never grows beyond the messages of one briefing, and every message requiring a rule reaches the model before it expires. The manual operator needs several minutes per message, and each step brings more work than can be completed before the next switching step. Working by urgency, the operator encodes the red messages late and never reaches the orange and yellow ones. As a result, the queue grows throughout the episode, and operational information expires before being incorporated into the model, delaying overall load restoration.

\subsubsection{Sensitivity to Operator Speed and Message Rate}

Fig.~\ref{fig:burst_sweep} compares the cases under varying operator processing times and message arrival rates. Halving the manual processing time improves performance, but only about half of the messages are incorporated in time, and some load is still switched off. With fewer messages, the manual operator keeps up with most updates and approaches the framework's performance. However, as the message rate increases, the manual case falls further behind, restored energy decreases, and more load is switched off. With the framework, about 90\% of messages are incorporated in time even at the highest rate (six messages per step), while restored energy remains close to optimal with minimal load interruptions. The few missed updates mostly involve crew holds expressed as line openings or merged with near-duplicate messages.

\begin{figure}[t]
\centering
\includegraphics[width=0.8\columnwidth]{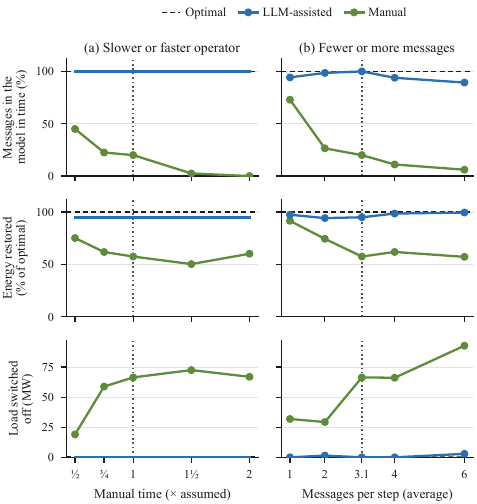}
\caption{Sensitivity to the operator's speed (a) and to the number of messages
per step (b).}
\label{fig:burst_sweep}
\end{figure}
\section{Conclusion}
\label{sec:conclusion}

This paper proposes an LLM-assisted framework for timely adaptation of power system restoration models using heterogeneous, unstructured operational information without requiring manual model modifications. The framework combines LLM-based interpretation with structured rules, deterministic model adaptation, and operator-supervised validation to support controlled and traceable modifications. Operator-guided refinement further improves subsequent interpretations without retraining the LLM. Evaluation across 425 test cases and three LLMs demonstrated substantial improvements in rule-generation accuracy, with the full framework achieving 98.3\%, 97.7\%, and 84.6\% for Gemma~4~31B, Qwen3.8-27B, and gpt-oss-120b, respectively, compared with 37.4--47.5\% without the framework. In a dynamic IEEE 30-bus restoration case study, the framework achieved restoration performance close to the ideal-information benchmark, satisfied critical-load deadlines, and avoided the load interruptions observed in the simulated manual workflow. These results demonstrate the potential of timely, verifiable model adaptation to support restoration decisions under evolving operational conditions. Future work will explore extending the rule catalog to more complex restoration scenarios and evaluating the framework using real-world operational information.


\bibliographystyle{IEEEtran}
\bibliography{references}

\end{document}